\documentclass[%
 reprint,
 amsmath,amssymb,
pra,
]{revtex4-2}

\usepackage{graphicx}
\usepackage{dcolumn}
\usepackage{bm}

\begin{document}


\title{Raman mode selection in dye-infused Indian peafowl \\ feather lasers with scattering-based feedback}

\author{Rebecca R. Robinson}
\author{Manuel Giron}
\author{Hengzhou Liu}
\affiliation{%
 Department of Physics, Florida Polytechnic University, Lakeland, FL 
}%
\author{Jessica Martin}
\affiliation{%
 Department of Biology, Chemistry, and Chemical Engineering, Florida Polytechnic University, Lakeland, FL 
}%
\author{Evan R. Adamek}
\author{Nathan J. Dawson}
\email{ndawson@floridapoly.edu}
\affiliation{%
 Department of Physics, Florida Polytechnic University, Lakeland, FL 
}%


\date{\today}

\begin{abstract}
Laser emission from dye-infused Indian peafowl tail feathers was recently reported at two conserved wavelengths regardless of which color region of the eyespot was pumped, which raised the question of what structure could produce such reproducible resonances. Here, we show that the conserved lines do not originate from a feather-specific photonic structure. The same lines persist in leucistic feathers that lack melanin rods and appear in a feather from a structurally distinct parrot species. Wavelength tracking with a tunable optical parametric oscillator pump shows that the emission lines follow the pump at fixed energy separations that match resonance-enhanced vibrational modes of rhodamine 6g. A fluorescein-infused feather shows the same behavior at the Raman shifts of fluorescein. Repeated wet/dry dye cycling raises the dye density within the feather to $\sim 10^{20}~\mathrm{cm}^{-3}$, and the narrow lines emerge only after dye cycling and only while the feather remains wet. The narrow lines exhibit a pump threshold below that of random laser emission. These results indicate that stimulated Raman scattering of the pump seeds scattering modes that are amplified by the electronic gain of the dye, which produces a mode-selected laser from a disordered biological medium without a specialized resonant structure.
\end{abstract}

\maketitle


\section{Introduction}
\label{sec:intro}

Laser emission from the eyespot of male Indian peafowl (\textit{Pavo cristatus}) tail feathers after infusing them with rhodamine 6g (R6g) via a wet/dry cycling process was recently shown to occur at two conserved wavelengths, $\sim 574~\mathrm{nm}$ and $\sim 583~\mathrm{nm}$, regardless of which color region of the eyespot was pumped.\cite{fiori25.01} This observation was surprising and offered a new perspective on laser emission from biological scattering media, where the reported mechanisms are frequently associated with random lasers.\cite{song10.01,campo14.01,li21.02,hu26.01} Because the peafowl eyespot's color regions are each built from a different melanosome lattice spacing,\cite{mahato12.01,medin15.01,freye20.01} and because the reflection band edges of that lattice show low dispersion, Fiorito et al. \cite{fiori25.01} concluded the resonance was unlikely to be seated in the melanosome-based photonic crystal that is responsible for structural color. Random lasers with high cavity-$Q$ mode competition in scattering media are the de facto explanation when narrow laser peaks are identified in spectra.\cite{azmi22.01,ni23.01,dearm24.01} These random lasers rely on multiple-scattering feedback among disordered scatterers, where they are not expected to reproduce the same emission wavelengths at different physical locations, let alone across different scattering sources such as feathers from different species.

The previous reasoning leaves us with the question, if the melanin rods do not contribute to reproducibility and stability of the high-$Q$ laser lines, then what is the mechanism for the highly conserved set of laser lines emitted from these feathers? There are many possibilities that could be intrinsic to the system, e.g., microcavities based on repeated structures. Periodic dielectric stacks are well-established architectures for distributed feedback and distributed Bragg reflector lasers across both synthetic spin-coated or co-extruded polymer multilayers \cite{scoto10.01,andre12.01,andre13.01,lu20.01,dawso23.01,qures26.01} and natural iridophore platelets.\cite{gur15.01,zhang19.01,dawso22.01,sheff24.01,tao26.01,liu26.01} Even in biological structures that have a great deal of variability in macroscopic geometry, there are fundamental structures such as quasi-ordered spongy $\beta$-keratin nanostructures that produce non-iridescent structural color.\cite{prum98.01,noh10.01} Furthermore, there are potential dynamic explanations that utilize the pump-induced organization of structures from linear optics such as highly regular microbubble formation for whispering gallery mode cavity lasers,\cite{sato20.01} a resonator geometry also found in liquid crystal microdroplets \cite{humar09.01} and in the droplets, beads, and disks that produce laser emission within living cells and tissue.\cite{humar15.01,schub15.01,humar17.01,fikou18.01,schub20.01,dalak24.01}

The answer to the above question, as we will detail in this article, is not related to some specific type of resonance geometry, but rather, the mechanism originates from fundamental nonlinear optical characteristics of the dye molecules infused in the feathers. We show that the laser emission is indeed caused by feedback from the scattering medium; however, the multitude of resonant scattering modes amplified by a dye solution are seeded by stimulated Raman scattering (SRS) of the pump beam. This seeding results in a mode-selected laser with an extrinsic pump threshold that is lower than the random laser threshold. A coupled regime of SRS and random laser emission has been reported in dye solutions containing nonbiological scatterers and in dye-doped vesicular films, where narrow Raman lines of the dye emerge where they overlap the random laser spectrum.\cite{yashc10.01,yashc15.01,deoli19.01,vieir21.01} Hosseini et al. \cite{hosse21.02} further describe the Raman lines of rhodamine 6g as seeds that are amplified by multiple elastic scattering in a disordered colloid, which is the same seeding mechanism that we present here in dye-infused biological scattering media. Here, we use the same dye-cycling protocol as Fiorito et al.,\cite{fiori25.01} where we also show that the resulting high dye loading within the barbules provides both SRS and electronic gain from the excited dye molecules.

\section{Materials and Methods}
\label{sec:meth}

Tail feathers from male Indian peafowl (\textit{Pavo cristatus}) were sourced from Piokio through the online retailer Amazon. The leucistic peafowl tail feather (\textit{mut}. \textit{alba}) was purchased from a private seller (Etsy) and was naturally molted, as stated by the seller. The Yellow-naped Amazon parrot (\textit{Amazona auropalliata}) tail feather was also collected after a natural molt. All feathers were used without cleaning or other treatment prior to dye infusion.

Feathers were infused with dye following the wet/dry cycling protocol of Fiorito et al.\cite{fiori25.01}  The laser dyes R6g and fluorescein were each dissolved at $12~\mathrm{g/L}$ in a $70\%$ ethanol solution. In each cycle, the feather was wetted with the dye solution and then left to dry under ambient conditions for $\geq 1~\mathrm{hr}$. The dye loading was quantified by extraction. Sections of $40~\mathrm{mg}$ were cut from R6g-infused feathers after one to four wet/dry cycles, with a different feather for each cycle number, and immersed in $100~\mathrm{ml}$ of methanol for $30~\mathrm{min}$. A $5~\mathrm{ml}$ aliquot of each extract was diluted into $10~\mathrm{ml}$ of methanol, and absorbance spectra were recorded with a Cary 60 UV-vis spectrophotometer in a $1~\mathrm{cm}$ cuvette.

Emission spectra at a fixed pump wavelength were collected with the second harmonic ($532~\mathrm{nm}$) of a Continuum Surelite I laser with a pulse duration of $\sim 5~\mathrm{ns}$ at a repetition rate of $10~\mathrm{Hz}$. For wavelength tracking, an optical parametric oscillator pumped by the third harmonic ($355~\mathrm{nm}$) of a Continuum Surelite II Nd:YAG laser provided a tunable pump with a linewidth of $\sim 1~\mathrm{nm}$. The pump was focused onto the feather to a Gaussian spot of $\sim 400~\mu\mathrm{m}$ full width at half maximum (FWHM). Pulse energies were measured with an Ophir PE10BF-C, and fluences are reported as Gaussian peak values, $F = 4\ln 2\,E/(\pi w_\mathrm{FWHM}^2)$, such that a $\sim 80~\mu\mathrm{J}$ threshold from a representative input-output graph corresponds to $\sim 40~\mathrm{mJ/cm^2}$.

Emission was collected at $\sim 20^\circ$ from the normal and directed to an Ocean Optics HR4000 spectrometer, with each spectrum representing a single pulse. The instrument resolution was taken as the $\sim 0.5~\mathrm{nm}$ FWHM of the scattered $532~\mathrm{nm}$ pump. Peak centers and widths were obtained by fits of Gaussian profiles, and Raman shifts were computed from the measured pump and emission peak wavelengths. The threshold was determined from a piecewise-linear fit of the integrated line area versus pump energy, with $95\%$ confidence and prediction bands.

\section{Results}
\label{sec:res}

\begin{figure}[t]
\centering\includegraphics[scale=1]{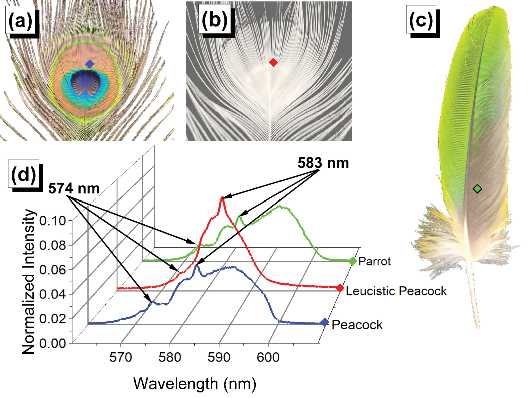}
\caption{Images of a (a) peacock tail feather eyespot, (b) leucistic peacock tail feather, and (c) parrot tail feather. The diamond markers denote the location of the incident pump beam after the feather was infused with R6g. (d) Emission spectra of different R6g-infused bird feathers above the laser threshold for the Indian peafowl tail feathers.}
\label{fig:fig1}
\end{figure}

To understand the mechanism behind the peacock laser, we first need to understand the role of the iridescence-producing melanin rods. Figure \ref{fig:fig1}(a) is an image of the eyespot on a male Indian peafowl (\textit{Pavo cristatus}) tail feather, which was later infused with R6g through the standard dye-cycling process.\cite{fiori25.01} Figure \ref{fig:fig1}(d) shows a typical emission spectrum from a peacock feather eyespot color region after being infused with R6g when pumped just above threshold, which depicts the conserved emission lines emerging from the background photoluminescence. Note that the same laser line wavelengths appear across all color regions; however, one emission line can dominate over the other depending on the gain profile, which is primarily affected by reabsorption and based on the average pathlength of a photon generated in that region of the material.

To determine the extent to which the melanin rods participate in the feedback mechanism responsible for laser emission, a R6g-infused leucistic peacock feather (\textit{mut}. \textit{alba}) was studied. Figure \ref{fig:fig1}(b) shows a leucistic tail feather from a male Indian peafowl. The white color is caused by scattering in the absence of the iridescence-causing melanin rods, which is a result of a genetic mutation. The leucistic peacock feather's keratin cortex, axial helical pitch, lateral filament spacing, and crystalline core radius have been shown to be structurally indistinguishable from the colorful feathers.\cite{pabis10.01,weiss11.01}

Figure \ref{fig:fig1}(d) shows an emission spectrum from the dye-infused leucistic peacock tail feather when pumped at the same intensity as the peacock eyespot. The $574~\mathrm{nm}$ and $583~\mathrm{nm}$ lines persist in leucistic feathers without the melanin rods, although we were unable to find a location on the feather that showed the emission lines emerging as prominently as those found in the iridescent peafowl feathers. The persistent lines emitted from the leucistic feather indicate that the melanin rods found in the eyespot of colorful peacock feathers do not participate in mode selection. The weaker spectral signature, however, does suggest that the rods can contribute to the net $Q$ factor to produce relatively narrow emission lines.

Because the same peaks appear in the white leucistic feathers, we also tested a dye-infused feather from a relatively far-removed avian species. The Yellow-naped Amazon parrot (\textit{Amazona auropalliata}) tail feather \cite{barns18.01} used in this study is shown in Figure \ref{fig:fig1}(c) prior to undergoing the dye infusion process. After being infused with dye and pumped above the threshold fluence of the peafowl eyespot, the same two $574~\mathrm{nm}$ and $583~\mathrm{nm}$ emission lines were observed as shown in Figure \ref{fig:fig1}(d). Feathers of a given species vary considerably at the macroscopic scale, so the probability that random scattering alone would produce the same set of emission lines from feather to feather is exceptionally low. The observed reproducibility therefore cannot be coincidental. Similarly, consistently observing the same emission lines across species with different microscopic structures is also quite low in probability if the emission modes are selected through cavity resonances that naturally occur within the feathers.

\begin{figure}[t]
\centering\includegraphics[scale=0.9]{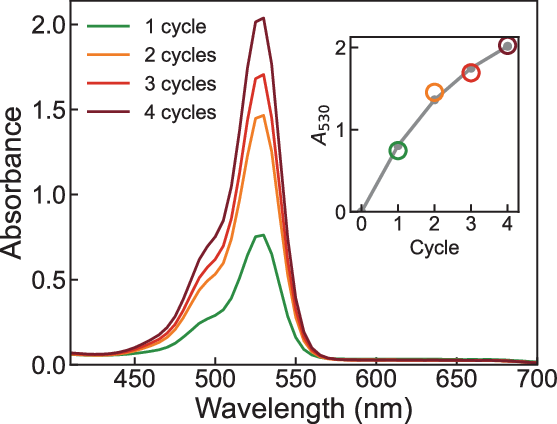}
\caption{Absorbance spectra of methanol extracts from $40~\mathrm{mg}$ sections of R6g-infused peacock feathers after one to four wet/dry cycles. The inset shows the absorbance at $530~\mathrm{nm}$ versus the number of cycles (open circles), where each point is from a different feather, along with the fitted discrete map (gray).}
\label{fig:fig2}
\end{figure}

An interesting aspect to these systems is that the lines begin to appear and become more prominent upon wet/dry dye cycling. The dye loading within the feathers was quantified by extraction in methanol, as described in Section \ref{sec:meth}. Figure~\ref{fig:fig2} shows the absorbance spectra of the extracts, where the monomer band at $530~\mathrm{nm}$ keeps the same shape for each number of cycles while its absorption coefficient increases with each cycle. The largest increase occurs after the first cycle, which includes dye deposited on the surface of the feather, and each subsequent cycle adds a smaller amount. The loading after $n$ cycles is described by a discrete map, $L_n = (1-r)L_{n-1} + b$, where each wet step adds a fixed amount of dye $b$ and redissolves a fraction $r$ of the existing deposit such that $L_n = L_\infty\left[1-(1-r)^n\right]$ with $L_\infty = b/r$. A fit to the extract absorbance yields $r = 0.31 \pm 0.06$ and a saturated loading of about $8\%$ of the feather mass. After 4 cycles, the feather reaches around $77\%$ of saturation. The dye density averaged over the feather volume after four cycles is $\sim 10^{20}~\mathrm{cm}^{-3}$, which is about seven times larger than the dye density of the infusion solution.

\begin{figure}[t]
\centering\includegraphics[scale=1]{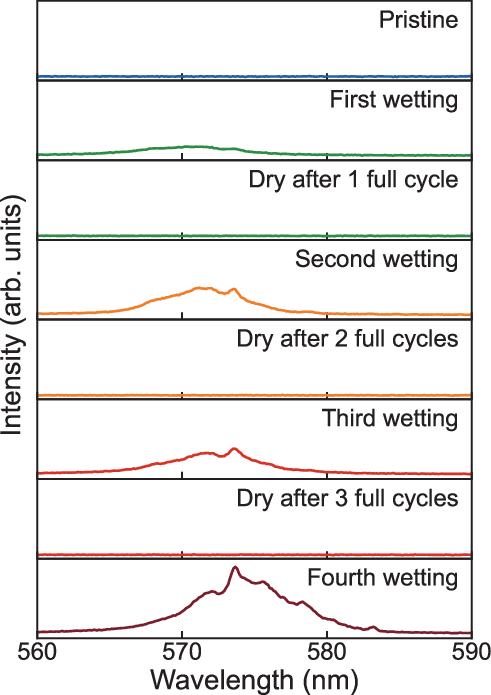}
\caption{Emission spectra from the blue region of a peacock tail feather eyespot pumped at $532~\mathrm{nm}$ after each step of the R6g wet/dry cycling process, shown on a common intensity scale. Panels of the same color share a cycle.}
\label{fig:fig3}
\end{figure}

The narrow emission lines emerge progressively over successive wet/dry cycles. Figure~\ref{fig:fig3} shows emission spectra from the blue region of a peacock eyespot after each step of the wet/dry cycling process, where each wet spectrum was collected after infusing the feather with the R6g solution and each dry spectrum was collected at the same general location after the solvent evaporated. The pristine feather and the feather after each dry step produce no detectable emission between $560~\mathrm{nm}$ and $590~\mathrm{nm}$ at the same pump energy, whereas each wet step produces a photoluminescence band that is strongest after the fourth infusion. A narrow line at $\sim 574~\mathrm{nm}$ emerges by the second wet step. After the fourth infusion, the narrow feature at $\sim 574~\mathrm{nm}$ is joined by the onset of a $\sim 583~\mathrm{nm}$ peak along with the additional Raman line in between. These two $\sim 574~\mathrm{nm}$ and $\sim 583~\mathrm{nm}$ lines correspond to shifts of approximately $1363~\mathrm{cm}^{-1}$ and $1648~\mathrm{cm}^{-1}$ from the $532~\mathrm{nm}$ pump.

The dye loading of Figure~\ref{fig:fig2} is the reason that the Raman-seeded lines emerge only after repeated cycles. The stimulated Raman gain rate scales linearly with the ground-state dye density as discussed in Section \ref{sec:disc}, where the nearly two-and-a-half-fold increase in loading from the first to the fourth cycle raises the stimulated Raman gain rate by the same factor. The $574~\mathrm{nm}$ line first appears when the loading has increased by a factor of about $1.7$ relative to the first cycle whereas the $583~\mathrm{nm}$ line appears only after the fourth cycle. The higher dye density both increases the Raman gain and shifts the gain envelope to the red through reabsorption. Therefore, the narrow lines require both the dye density accumulated through repeated cycles and the presence of solvent within the feather.

\begin{figure*}[t]
\centering\includegraphics[scale=0.88]{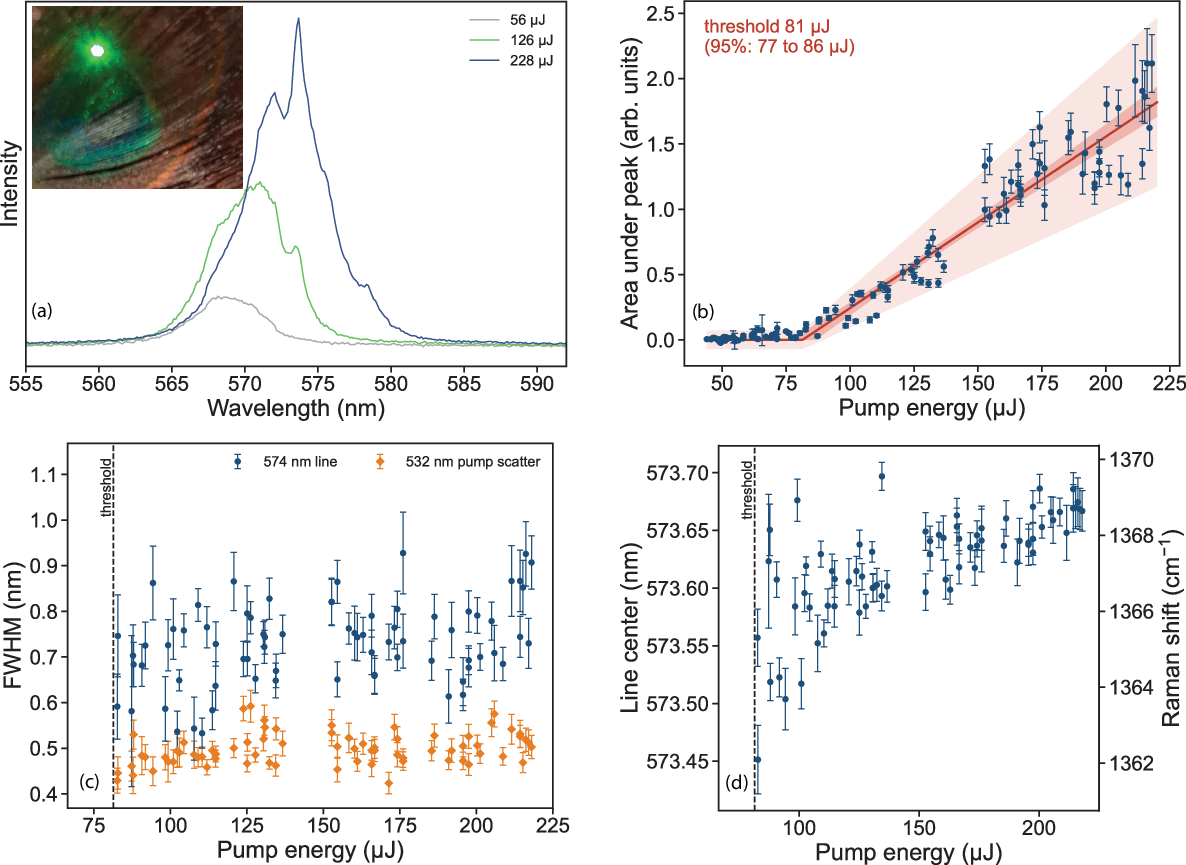}
\caption{Pump dependence of the $\sim 574~\mathrm{nm}$ line from a R6g-infused Indian peafowl tail feather eyespot pumped at $532~\mathrm{nm}$. (a) Emission spectra at three pump energies, where the inset shows the pump location on the eyespot. (b) Integrated area of the $574~\mathrm{nm}$ line versus pump energy with a piecewise-linear fit, its $95\%$ confidence band (dark shading), and prediction band (light shading). (c) Full width at half maximum of the $574~\mathrm{nm}$ line (circles) and of the scattered pump (diamonds). (d) Center wavelength of the $574~\mathrm{nm}$ line and the corresponding Raman shift. Dashed lines in (c) and (d) mark the threshold.}
\label{fig:fig4}
\end{figure*}

The pump dependence of the conserved lines was measured at a low-threshold location on a R6g-infused Indian peafowl eyespot, marked in the inset of Figure~\ref{fig:fig4}(a). At low pump energy, the emission consists of the broad photoluminescence band centered near $569~\mathrm{nm}$, whereas a narrow peak emerges near $574~\mathrm{nm}$ at higher pump energy which dominates the spectrum at the highest pump energy scanned. The $583~\mathrm{nm}$ line was suppressed at this location by the placement of the local gain profile of the color region and the reduced number of dye infusion cycles. Shifts in the local gain profile across the feather color regions were previously reported.\cite{fiori25.01} The integrated area of the $574~\mathrm{nm}$ line in Figure~\ref{fig:fig4}(b) remains at the background level at low pump energy and grows linearly above a threshold of $81~\mu\mathrm{J}$, with a $95\%$ confidence interval of $77~\mu\mathrm{J}$ to $86~\mu\mathrm{J}$ from a piecewise-linear fit. The full width at half maximum of the line in Figure~\ref{fig:fig4}(c) remains between $\sim 0.55$ and $0.9~\mathrm{nm}$ over the full range above threshold, only slightly broader than the $\sim 0.5~\mathrm{nm}$ width of the scattered pump that sets the instrument resolution and far narrower than the photoluminescence band. The line center in Figure~\ref{fig:fig4}(d) shifts by $\sim 0.2~\mathrm{nm}$ toward longer wavelength as the pump energy increases, which corresponds to a change of $\sim 7~\mathrm{cm}^{-1}$ in the apparent Raman shift, with the steepest change just above threshold.

\begin{figure}[t]
\centering\includegraphics[scale=1.12]{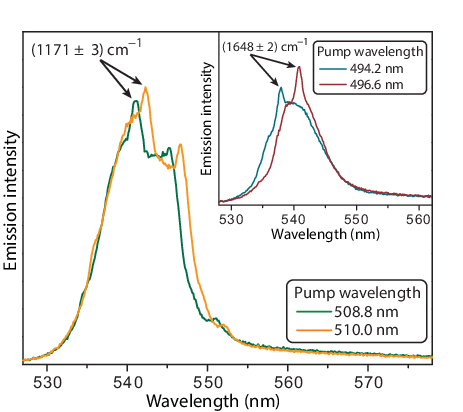}
\caption{A set of emission spectra for a fluorescein-infused leucistic peacock tail feather which illustrate a shift in the prominent emission line when the OPO pump wavelength is adjusted. The inset shows another set of emission spectra for a different set of pump wavelengths.}
\label{fig:fig5}
\end{figure}

To test whether the phenomenon was only confined to a spectral region that overlapped with the $1~\mathrm{wt.\%}$ R6g gain envelope in a $70\%$ ethanol solution, the leucistic peacock tail feather was dye cycled with fluorescein at the same concentration and with the same solution parameters. An optical parametric oscillator (OPO) fed with the third harmonic of a nanosecond Nd:YAG was used as the pump. Again, there were distinct emission lines prior to any significant spectral signature that could be attributed to a set of prominent resonant random laser peaks. Interestingly, the resultant emission lines produced in the fluorescein-infused feather were similar in energy separation from the pump with respect to the R6g-infused feathers. Because an OPO was used to pump the fluorescein-infused feather, it could be tuned to track any shifts in the emission lines that emerge from the gain envelope. When shifting the pump beam's wavelength by a small amount, the emission peaks shift by approximately the same photon energy as shown in Figure \ref{fig:fig5}. The shift of the emission peaks with the pump wavelength establishes a Raman origin for the emission lines, and additional observations listed in Section~\ref{sec:disc} indicate that the Raman contribution is stimulated.

In Figure \ref{fig:fig5}, pump wavelengths of $508.8~\mathrm{nm}$ and $510.0~\mathrm{nm}$ respectively produce emission peaks at $541.1~\mathrm{nm}$ and $542.3~\mathrm{nm}$. This shift corresponds to a calculated Raman mode of $\left(1171\pm 3\right)~\mathrm{cm}^{-1}$, which agrees with the $1171~\mathrm{cm}^{-1}$ Raman mode reported by Wang et al. for a pH 9.1 solution of fluorescein.\cite{wang01.01} When pumping at $494.2~\mathrm{nm}$ and $496.6~\mathrm{nm}$, the emission peaks are respectively $538.0~\mathrm{nm}$ and $540.9~\mathrm{nm}$. This line corresponds to a Raman mode of $\left(1648\pm 2\right)~\mathrm{cm}^{-1}$, where the uncertainty is estimated from precision rather than the measurement spread. This second line is about $12~\mathrm{cm}^{-1}$ above the $1636~\mathrm{cm}^{-1}$ value reported by Wang et al.\cite{wang01.01}

\begin{figure}[t]
\centering\includegraphics[scale=1]{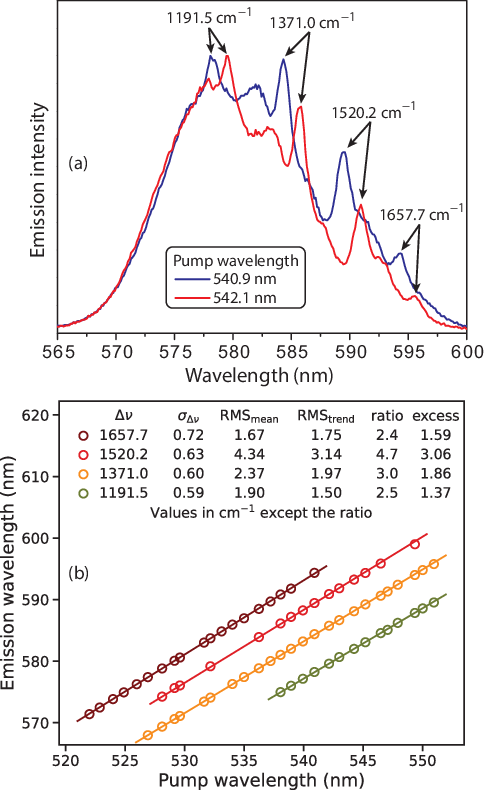}
\caption{(a) Two emission spectra from a R6g-infused peacock tail feather eyespot pumped at different wavelengths. (b) The peak wavelengths seeded by Raman scattering of the pump over a broad range of pump wavelengths.}
\label{fig:fig6}
\end{figure}

To confirm that the conserved laser modes at $\sim 574~\mathrm{nm}$ and $\sim 583~\mathrm{nm}$ in a previous peacock feather laser report \cite{fiori25.01} are due to SRS seeding, the eyespot of a R6g-infused peacock tail feather was pumped by the OPO. Figure \ref{fig:fig6} shows emission spectra collected for the R6g-infused tail feather. When the wavelength of the OPO that pumps the sample is shifted, the noteworthy emission lines shift by the same photon energy, which shows that the laser lines observed by Fiorito et al. \cite{fiori25.01} are caused by Raman scattering seeding of the pump. Therefore, the laser line wavelengths are not conserved by the feather structure.

Let us now consider the SRS lines that seed the feather-based lasers. Pumping with an OPO and shifting the operating wavelength produces a corresponding shift in the emitted laser peaks as shown in Figure \ref{fig:fig6}(a). Away from the gain maximum, the Raman lines share the $\sim 1~\mathrm{nm}$ width of the attenuated pump line and are therefore limited by the pump linewidth, whereas emission lines near the gain maximum carry up to $\sim 30~\mathrm{cm}^{-1}$ of additional width. Single-pass amplification cannot produce this additional width because the gain would only narrow a spontaneous Raman line. Therefore, the resultant linewidths are consistent with several feedback modes near threshold within each Raman band. Multipeak fitting reveals four separate lines that track with the pump, where the peak wavelengths are given in Figure \ref{fig:fig6}(b). The longest wavelength peak corresponds to a calculated Raman shift of $1657.7\pm 1.7~\mathrm{cm}^{-1}$. The next longest-wavelength line given in Table \ref{tab:raman} produces weak emission with a broad spectral profile when on the short-wavelength edge of the gain envelope, where a sharp laser peak appears consistently only on the long-wavelength side of the gain profile. The calculated Raman shifts for the shorter wavelength peaks are also given in Table \ref{tab:raman}. Each of these peaks translates to a vibrational mode of R6g, where all four lines lie above the reported literature values. Peaks 1, 3, and 4 are $4$ to $6~\mathrm{cm}^{-1}$ above the resonance Raman shifts of R6g in aqueous solution, and Peak 2 is $\sim 11~\mathrm{cm}^{-1}$ above the corresponding solution value.\cite{hilde84.01} This broad profile also leaves the fitted center of Peak 2 the least certain of the four lines.

The Raman shifts in Table~\ref{tab:raman} were obtained above threshold, where Figure~\ref{fig:fig4}(d) shows that the apparent Raman shift of the $574~\mathrm{nm}$ line rises to the value estimated from Figure~\ref{fig:fig6}(b) after starting from below the solution value near threshold. The upward offsets relative to the spontaneous resonance Raman values are therefore consistent with this pump-dependent shift of the emission lines above threshold rather than a fixed property of the dye environment. The offsets are larger relative to surface-enhanced and stimulated resonance Raman measurements.\cite{he12.01, shim08.01} Here, there is no surface enhancement; however, pumping within the absorption band increases the resonance Raman cross section by more than two orders of magnitude compared with off-resonant excitation in the red,\cite{shim08.01, meyer10.01} which increases both the spontaneous Raman seed and the stimulated Raman gain.

\begin{table*}[htbp]
\centering
\caption{Comparison of observed shifts with literature values for R6g}
\label{tab:raman}
\renewcommand{\arraystretch}{1.15}
\begin{tabular}{@{}l c c c c@{}}
\hline
 & $\Delta\nu_\mathrm{laser}$ (cm$^{-1}$) & $\Delta\nu_\mathrm{a}$ (cm$^{-1}$) \cite{hilde84.01} & $\Delta\nu_\mathrm{b}$ (cm$^{-1}$) \cite{he12.01} & $\Delta\nu_\mathrm{c}$ (cm$^{-1}$) \cite{shim08.01} \\
\hline
Peak 1 & $1657.7 \pm 1.7$ & 1652 & 1648 & 1647 \\
Peak 2 & $1520.2 \pm 4.5$ & 1509 & 1507 & 1504 \\
Peak 3 & $1371.0 \pm 2.4$ & 1365 & 1360 & 1356 \\
Peak 4 & $1191.5 \pm 2.0$ & 1187 & 1183 & 1172 \\
\hline
\end{tabular}

\footnotesize
\raggedright
$^\mathrm{a}$Resonance Raman, $8.35\times10^{-4}~\mathrm{M}$ aqueous solution, $457~\mathrm{nm}$.
$^\mathrm{b}$Surface-enhanced Raman on Au-coated carbon nanotubes.
$^\mathrm{c}$Stimulated resonance Raman, $48~\mu\mathrm{M}$ in MeOH:H$_2$O, $532~\mathrm{nm}$.
\end{table*}

\begin{figure*}[t]
\centering\includegraphics[scale=0.83]{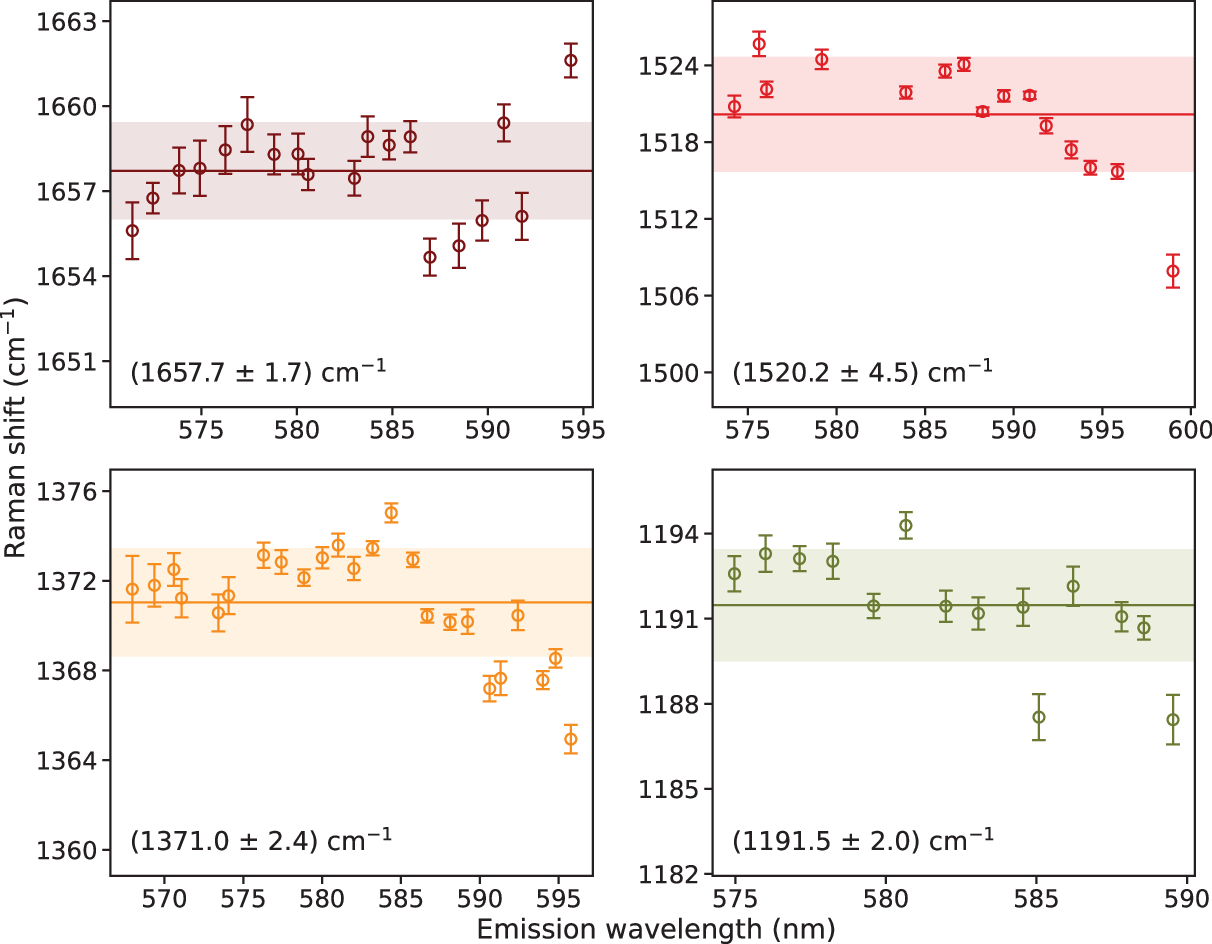}
\caption{Raman shift of each tracked emission line versus emission wavelength for a R6g-infused Indian peafowl eyespot pumped by the OPO. Horizontal lines and shaded bands mark the mean and one standard deviation of each set, with the values given in each panel. Error bars are the fit uncertainties of the individual peak centers.}
\label{fig:fig7}
\end{figure*}

Figure \ref{fig:fig7} shows the Raman shift of each of the four tracked lines as a function of emission wavelength as the OPO pump is tuned across the gain envelope. Each line remains locked to a vibrational frequency of R6g over a tuning range of $15$ to $28~\mathrm{nm}$, which confirms that the emission wavelength is set by the pump wavelength and the vibrational modes of the dye rather than by a fixed resonance of the feather. The mean shifts given in each panel are those listed in Table~\ref{tab:raman}. The individual shifts scatter about each mean with standard deviations of $1.7$ to $4.5~\mathrm{cm}^{-1}$, and the RMS scatter about a linear trend in emission wavelength remains $1.5$ to $3~\mathrm{cm}^{-1}$, which is $2.4$ to $4.7$ times the uncertainty of the individual peak fits. A Raman line amplified without feedback would follow the pump without this excess scatter, whereas a finite set of discrete scattering modes within each Raman band would pull the emission toward whichever mode lies closest to the Raman resonance at each pump wavelength. The largest deviations from the mean shift occur near the edges of the gain envelope, where the lines are weakest.

\section{Discussion}
\label{sec:disc}

The following set of experimental observations constrains the possible mechanisms of laser emission from the dye-infused feathers.
\begin{enumerate}
\item The same set of emission lines appears across all color regions of the peafowl eyespot as well as in leucistic peafowl and parrot tail feathers.
\item The emission lines shift with the pump wavelength, where the separations correspond to vibrational modes of the dye.
\item For a fixed pump wavelength, Raman-shifted lines within the gain envelope emerge as narrow peaks, while those outside the gain envelope are not observed, even though all lines share the same pump detuning from the electronic absorption.
\item Laser emission occurs only when the dye-cycled feather remains wet after the final cycle, where a dried feather with the same dye loading does not produce the detectable emission lines.
\item Dye infusion from a single wetting does not produce narrow emission lines, which requires the repeated wet/dry dye cycling to build up a sufficient dye density within the feather.
\item The narrow emission lines exhibit a pump threshold, and they emerge near threshold prior to the appearance of random laser peaks.
\item The intensity of a shifted line from peacock feather data is non-monotonic as it is tuned across the gain envelope, and the Raman shifts scatter by $2.4$ to $4.7$ times the fit uncertainty.
\end{enumerate}

Observation 1 indicates that the highly reproducible laser emission lines are not random, yet they also do not originate from a regular resonant structure within the feather. The same lines even appear in leucistic feathers that lack the iridescent structural color of the melanin rods. This result supports the earlier conclusion of Fiorito et al.\cite{fiori25.01} that the melanosome lattice does not set the emission wavelengths. Observation 2 confirms that the emission lines require, at least in part, a Raman process. Observations 3 and 4 distinguish the present mechanism from the competition between random laser emission and stimulated Raman scattering reported in porous scattering media, where the two processes draw from the same pump but act independently. In the competition picture,\cite{bache14.01,gaikw15.01} Raman-shifted lines that fall outside the dye's gain envelope would be at least as prominent as those inside it because a purely stimulated Raman gain does not depend on the overlap of the Stokes line with the dye emission. Similarly, stimulated Raman scattering would persist in a dried feather, where the absence of fluorescence removes the competing random laser modes. Neither of these outcomes is observed. Instead, Observations 3 and 4 are consistent with the coupled regime of SRS and random laser emission reported in nonbiological scattering media, where only the Raman lines that overlap the random laser spectrum emerge.\cite{yashc10.01,yashc15.01,deoli19.01,vieir21.01} The wet requirement further shows directly that the electronic gain of the dye is necessary for the emission lines in the feathers at these pump fluences, which distinguishes the present system from a random Raman laser where the Raman process provides the primary gain.\cite{hosse21.01,ni23.01} Observation 5 suggests that the dye accumulates within the barbules over repeated wet/dry cycles, likely as a deposit or aggregate left behind upon evaporation of the solvent, since a single long soak does not produce laser emission. The wet requirement of Observation 4 then points to a coexistence of solid and dissolved dye after the final cycle, where the dense deposit favors stimulated Raman scattering and the surrounding near-saturated solution provides the electronic gain absent in the dried feather. Observation 6 cannot be explained by a purely spontaneous Raman seed. The resonance Raman differential cross section of rhodamine 6g near $532~\mathrm{nm}$ is $\sim 10^{-24}~\mathrm{cm}^2~\mathrm{sr}^{-1}$ for the strongest lines,\cite{shim08.01,meyer10.01} corresponding to an angle-integrated cross section of $\sim 10^{-23}~\mathrm{cm}^2$, whereas the absorption cross section is $\sim 4\times10^{-16}~\mathrm{cm}^2$ and fluorescence quantum yield near unity. When each cross section is divided by its spectral width, $\sim 15~\mathrm{cm}^{-1}$ for a Raman line and $\sim 1300~\mathrm{cm}^{-1}$ for the fluorescence band, the spontaneous Raman contribution to any single scattering mode is between five and six orders of magnitude weaker than the fluorescence in that same mode. These observations require Raman seeding of scattering modes that are amplified by both the dye gain and stimulated Raman scattering. Observation 7 suggests feedback from many discrete scattering modes. The fitted pump-to-emission separations scatter by $1.5$–$3~\mathrm{cm}^{-1}$ (RMS) about their trends, which is about two to five times the $\sim 0.6~\mathrm{cm}^{-1}$ uncertainty of the individual peak fits and consistent with pulling of the emission lines by discrete scattering modes.

The Raman-shifted lines appear before any random laser lines. This apparent reduction in seeded laser mode threshold relative to a random laser threshold can be understood through a simplified model. Let us begin with the laser rate equations for a homogeneously pumped four-level laser,\cite{svelt10.01} generalized to a set of scattering modes with frequencies $\omega_k$,
\begin{equation}
\frac{dN}{dt} = R_p(\omega_p;t) - N\sum_k B(\omega_k)\,\phi_k - \frac{N}{\tau}\, ,
\label{eq:rateN}
\end{equation}
\begin{equation}
\frac{d\phi_k}{dt} = \left[B(\omega_k)V_aN - \frac{1}{\tau_k} + \Gamma_R(\omega_k,\omega_p;t)\right]\phi_k + S_k(t)\, ,
\label{eq:ratek}
\end{equation}
where $N$ is the population inversion density, $\phi_k$ is the number of photons in the $k$th scattering mode, $R_p$ is the pump rate, $B(\omega_k)$ is the stimulated-emission rate constant whose frequency dependence sets the gain envelope of the dye, $\tau$ is the upper-state lifetime, $V_a$ is the active mode volume, and $\tau_k$ is the photon lifetime of the $k$th mode as determined by the loss. Note that scattering transfer between modes is neglected for simplicity. Also, the time argument after the semicolon denotes a slowly varying envelope that changes negligibly over an optical period, such that the frequency and time arguments may be specified together.

Two distinct stimulated processes appear in Equation~\ref{eq:ratek}. The first term, $BV_aN$, is the stimulated emission rate from the excited dye population, which stores pump energy in the inversion over the upper-state lifetime. The term $\Gamma_R$ is the stimulated Raman gain rate from the ground-state population, where the Raman process draws energy directly from the pump and follows the pump intensity without delay. This rate is given by
\begin{equation}
\Gamma_R(\omega_k,\omega_p;t) = \frac{c}{n}\,g_R(\omega_k,\omega_p;t)\,I_p(\omega_p;t)\, ,
\label{eq:GammaR}
\end{equation}
where $n$ is the refractive index, $I_p$ is the pump intensity, and $g_R$ is the stimulated Raman gain coefficient written with an area-normalized line shape,\cite{gao25.01}
\begin{equation}
g_R(\omega_k,\omega_p;t) = \frac{8\pi^3c^2}{\hbar\,\omega_k^3\,n^2}N_0(t)\left(\frac{d\sigma_R}{d\Omega}\right)_{\omega_p} G(\omega_p-\omega_k-\Omega_v)\, .
\label{eq:gR}
\end{equation}
Here, $N_0(t) = N_T - N(t)$ is the ground-state population density, $(d\sigma_R/d\Omega)_{\omega_p}$ is the resonance Raman differential cross section at the pump frequency,\cite{shim08.01,meyer10.01} $\Omega_v$ is the vibrational frequency, and $G$ is an area-normalized Voigt profile in angular frequency that accounts for the homogeneous and inhomogeneous widths of the vibrational transition as well as the pump bandwidth. The resonance enhancement of the cross section when the pump lies within the absorption band of the dye makes $\Gamma_R$ large.

The source term,
\begin{equation}
S_k(t) = V_a\left[B(\omega_k)N(t) + s_R(\omega_k,\omega_p)\,N_0(t)\,I_p(\omega_p;t)\right] \, ,
\label{eq:Sk}
\end{equation}
contains spontaneous emission into the $k$th mode,\cite{svelt10.01} as well as spontaneous Raman scattering into the same mode with coupling coefficient $s_R$. The spontaneous Raman term in $S_k$ seeds the mode and scales with $N_0 I_p$, whereas the stimulated Raman term scales with $N_0 I_p\phi_k$, such that the photon population built in the mode by the dye gain provides the Stokes field required for stimulated Raman scattering. The scattering feedback is essential for the Raman contribution to become appreciable. At the incident threshold fluence of $\sim 40~\mathrm{mJ/cm^2}$ and a dye density of $\sim 10^{20}~\mathrm{cm}^{-3}$, Equations~\ref{eq:GammaR} and \ref{eq:gR} give $\Gamma_R \sim 10^{11}~\mathrm{s}^{-1}$, which represents an upper bound that assumes the full incident pump reaches the gain volume of a scattering mode. The pump coupling efficiency is anticipated to be far from unity. For example, a $10\%$ pump coupling efficiency gives $\Gamma_R \sim 10^{10}~\mathrm{s}^{-1}$ and a Raman growth time of $\sim 100~\mathrm{ps}$. A Stokes field without feedback escapes the pumped region within a photon lifetime $\tau_S$ of order $1~\mathrm{ps}$, over which the Raman gain provides an amplification of only $\Gamma_R\tau_S \ll 1$. A scattering mode held near threshold by the dye gain retains its photons over a much longer effective time, which allows the Raman term to accumulate during the nanosecond pump pulse.

Neglecting the source term near threshold and setting the bracket in Equation~\ref{eq:ratek} to zero for a mode centered on the Raman line, $\omega_k = \omega_p - \Omega_v$, gives the threshold population inversion density,
\begin{equation}
N_\mathrm{th} = \frac{1}{B V_a}\left(\frac{1}{\tau_k} - \Gamma_R\right),
\label{eq:Nth}
\end{equation}
which is valid while $\Gamma_R\tau_k < 1$. The threshold inversion of a Raman-seeded mode is therefore reduced relative to a random laser mode of the same photon lifetime. To illustrate how this reduction suppresses spatially overlapping random laser modes, consider a Raman-seeded mode with photon lifetime $\tau_1$ and active volume $V_{a1}+V_{as}$, and a random laser mode away from the Raman line with photon lifetime $\tau_2$ and active volume $V_{a2}+V_{as}$, where $V_{as}$ is the shared gain volume. For simplicity, $B$ is taken as common to both modes in a similar spectral region of the gain envelope, and $N$ is taken to be uniform across the shared and non-shared volumes. Once the Raman-seeded mode reaches threshold, the inversion clamps at
\begin{equation}
N_\mathrm{clamped} = \frac{1}{B\left(V_{a1}+V_{as}\right)}\left(\frac{1}{\tau_1} - \Gamma_R\right),
\label{eq:Nclamp}
\end{equation}
such that the random laser mode evolves as
\begin{equation}
\frac{d\phi_2}{dt} = \left[\frac{V_{a2}+V_{as}}{V_{a1}+V_{as}}\left(\frac{1}{\tau_1} - \Gamma_R\right) - \frac{1}{\tau_2}\right]\phi_2\, .
\label{eq:randclamp}
\end{equation}
For fully overlapping modes, $V_{a1}, V_{a2} \to 0$, the random laser mode is suppressed when $1/\tau_2 > 1/\tau_1 - \Gamma_R$, which for modes of comparable photon lifetime gives $d\phi_2/dt \approx -\Gamma_R\,\phi_2$. The Raman-seeded mode reaches threshold first, clamps the gain, and draws energy away from overlapping random laser modes at a rate set by the same $\Gamma_R$ that lowered its own threshold. Because $\Gamma_R$ scales with $N_0(t)$, this advantage is largest near threshold and diminishes as the pump bleaches the ground state at high fluence.

\section{Conclusion}
\label{sec:conc}

The conserved laser emission lines reported from R6g-infused peacock feather eyespots \cite{fiori25.01} do not arise from a specific resonant cavity structure, biological or otherwise, but from Raman scattering of the pump beam seeding preferred modes within an otherwise disordered scattering medium. The persistence of these lines in leucistic feathers that lack melanin rods, their reappearance at the same energy shifts in a parrot feather, and the appearance of pump-locked lines at the Raman shifts of fluorescein in a fluorescein-infused feather rule out a feather-specific photonic structure as the mechanism of the conserved set of laser peaks. Direct wavelength-tracking with an OPO pump confirms the mechanism as Raman seeded laser emission, where the emission lines shift in lockstep with the pump. These laser lines correlate with resonance-enhanced vibrational modes of R6g and fluorescein, which share a xanthene core. Therefore, Raman seeding is the mechanism by which birds of a different feather emit the same emission lines together. The coupling between SRS and random laser emission is known in nonbiological scattering media doped with laser dyes and pumped with high-fluence pulses,\cite{yashc10.01,yashc15.01,deoli19.01,vieir21.01,hosse21.02} and the present results extend Raman-seeded mode selection to biological scattering media without engineered scatterers. A conceptual model based on laser rate equations illustrates how this Raman seeding lowers the threshold of the seeded mode below that of the random laser. Once above threshold, the Raman-seeded modes clamp the gain and actively suppress competing random modes which explains why a single pair of wavelength shifts, rather than an unpredictable set of random-laser lines, dominates the emission across widely varying, disordered biological media infused with dye.

\begin{acknowledgments}
This material is based upon work supported by the National Science Foundation (Grant No. 2337595). Rebecca Robinson thanks Leah Dawidowicz and her parrot Lucky for the molt tail feathers.
\end{acknowledgments}


%

\end{document}